\documentclass[11pt]{article}
\usepackage[T1]{fontenc}
\usepackage[utf8]{inputenc}
\usepackage{lmodern}
\usepackage{textcomp}
\usepackage[margin=1in]{geometry}
\usepackage{microtype}
\usepackage{graphicx}
\usepackage{caption}
\usepackage{longtable,booktabs,array,calc}
\usepackage{amsmath,amssymb}
\usepackage{xurl}
\usepackage[hidelinks]{hyperref}
\makeatletter
\def\fnum@table{}
\makeatother
\title{Verified but Not Validated: Community Recognition as an Engineering Requirement for AI in Real-World Systems}
\author{Sharifa Sultana\\
\small Siebel School of Computing and Data Science\\
\small University of Illinois Urbana-Champaign, Urbana, IL, USA\\
\small \texttt{sharifas@illinois.edu} \and
Navid B. Saleh\\
\small Maseeh Dept. of Civil, Architectural and Environmental Engineering\\
\small University of Texas at Austin, Austin, TX, USA\\
\small \texttt{navid.saleh@utexas.edu}}
\date{}
\begin{document}
\maketitle
\begin{abstract}
AI is entering real-world engineering, from water treatment and agriculture to infrastructure planning, and it is increasingly declared ready on the strength of accuracy, robustness, and data. These are verification criteria: they show that a system was built right, not that it is the right system for the people who will live with it. Engineering practice has no requirement type, validation step, or readiness criterion for community recognition, and AI is now being inserted at the very point where community meaning should enter design, as models summarize interviews and draft requirements. We examine this problem using published evidence on household water chlorination in rural Kenya, where an effective technology went largely unused until its design fit how households collect water. We then take a position: community recognition is an engineering requirement, not an ethical add-on; it must be validated before design, and AI in real-world engineering applications is ready only when it recognizes, empowers, and adapts to the community it serves, not merely when it performs well. We operationalize the position as a recognition requirement lifecycle and a relational readiness test, with templates engineers can adopt.
\end{abstract}

\hypertarget{introduction}{%
\section{1 Introduction}\label{introduction}}

Engineering has a mature vocabulary for asking whether a system works. Verification asks whether a product meets its specification; validation asks whether the specification captured the right need {[}2{]}. In practice, the second question is often answered by proxy: if a technology performs and stakeholders were consulted, it is assumed to fit. AI is now entering real-world engineering through forecasting, process control, siting, and advice, and its readiness is judged almost entirely on verification evidence: accuracy, robustness, and data availability. Even readiness assessments that look beyond the technology, such as national studies of gaps in curriculum, infrastructure, and governance {[}24{]}, rarely ask whether a system fits the community it will serve.

AI also changes where community meaning enters design. Engineering teams increasingly use large language models (LLMs) to summarize interviews, synthesize stakeholder input, and draft requirements, and generative AI is already reshaping how design choices are made in participatory settings {[}8{]}. These models carry the cultural defaults of their training data {[}26{]} and can rewrite local knowledge into dominant narratives even when local evidence is supplied {[}28{]}. The step at which a community's meaning should shape a design is being automated, and nothing in standard practice checks it.

\textbf{Problem statement.} Engineering practice has no requirement type, validation step, or readiness criterion for community recognition. Technologies can therefore be verified and still fail the people they serve, and AI threatens to make that failure faster, larger, and harder to see. We ask: (RQ1) how does verification-based readiness miss communities, and what does that cost? (RQ2) what should replace it as AI enters real-world engineering?

We answer RQ1 conceptually, by naming three gaps that verification cannot see (Section 2), and through a case analysis that re-reads well-documented randomized trials of household water chlorination in rural Kenya (Section 3). We answer RQ2 with a position (Section 4) that treats recognition as a validated engineering requirement and readiness as a relation, operationalized as a lifecycle (Figure 1), a readiness test (Figure 2), and templates in the appendices. It complements work on AI-assisted assumption assessment {[}16{]} and on the unstated assumptions that shape computing research {[}12{]}.

\hypertarget{the-problem-three-gaps-verification-cannot-see}{%
\section{2 The Problem: Three Gaps Verification Cannot See}\label{the-problem-three-gaps-verification-cannot-see}}

Verification evidence describes a system and its operator. Three gaps explain how a system can pass it and still fail validation in a community.

\textbf{Resource gap.} Data, money, and technical capacity are unevenly distributed. Models are trained where data are rich and deployed where data are thin, so benchmark scores say little about under-resourced settings, and small costs to users can decide whether a technology is used.

\textbf{Formal infrastructure gap.} Many engineering tools assume formal systems: piped networks, sensors, metered demand, connectivity, and institutions to run them. In the United States, Native American households are far more likely than others to lack complete plumbing {[}5{]}; a tool built for a utility network has nothing to attach to there.

\textbf{Representation gap.} Engineering and AI vocabularies do not always encode the concepts communities use. Terms such as ``treatment'' and ``contamination'' can frame problems in ways that miss local understandings of balance, flow, or relationship {[}17, 18{]}, and meaning also lives in languages and visual practices that dominant categories flatten {[}4, 20{]}. LLMs widen this gap because they default to dominant framings {[}26, 28{]}, and narratives lose context when treated as generic datasets {[}25{]}.

The gaps compound: the communities with the least data and infrastructure are also the least represented in the vocabularies and corpora that AI learns from. Verification metrics are blind to all three.

\hypertarget{case-analysis-re-reading-the-kenyan-chlorine-trials}{%
\section{3 Case Analysis: Re-reading the Kenyan Chlorine Trials}\label{case-analysis-re-reading-the-kenyan-chlorine-trials}}

We chose the Kenyan trials because they are well documented, involve a technology whose performance is not in dispute, and contain both a failed and a successful design.

\textbf{What happened.} Dilute chlorine inactivates waterborne pathogens and cost about USD 0.30 a month. After several years of vigorous social marketing that raised awareness, fewer than 10\% of households used it regularly {[}7{]}. When researchers placed free dispensers at the springs where people collected water, with a locally elected promoter, use reached about 40\% within three weeks, passed 60\% within six months, and stayed above 50\% two years later {[}7{]}; later work linked such dispensers to lower child mortality {[}6{]}. A companion study found that protecting springs cut fecal contamination at the source by 66\%, but household water improved less because it was recontaminated after collection {[}10{]}.

\textbf{Verification passed; validation failed.} The chlorine was never the problem. The initial approach met its disinfection objective but did not achieve regular household use. The cited studies document use; they do not report a community-defined validation assessment. The spring study shows the same pattern inside infrastructure: the system was verified at the spring, while the outcome that mattered was decided in the home.

\textbf{Recognition arrived late, as marketing.} Community meaning entered the original design only after deployment, as a behavior to be changed through promotion. Low use was read as a lack of awareness, yet awareness had already been raised {[}7{]}. Recognition was treated as a communications add-on, not a requirement.

\textbf{All three gaps were present.} Our reading of the published findings identifies resource, infrastructure, and representation gaps. Price was a barrier (resource gap). A product designed for treatment at home missed the moments when water was actually handled, at the spring and on the walk home (infrastructure gap). And the distance between knowing about a product and using it every day fell outside the program's categories (representation gap) {[}7{]}.

\textbf{A design change fixed it, not more persuasion.} The dispenser worked because it fit how households collect water: treatment happened at the source, the required mixing and wait time took place on the walk home, the chlorine was free, and its use was visible to neighbors {[}7{]}. Table 1 shows how a recognition-first process could have reached this design before deployment rather than after years of marketing.

\textbf{An AI-era replay.} Suppose the program ran today, and the team used an LLM to turn household interviews into requirements, or a model to site dispensers from road access and population data. The LLM could map local concepts onto standard terms and reproduce the low-awareness diagnosis {[}26, 28{]}; the siting model could miss which springs people actually use, and when. Both would pass verification. The failure would simply arrive faster and at larger scale.

\textbf{Table 1: Reconstruction} \textbf{of} \textbf{The Kenyan chlorine case} \textbf{using} \textbf{a recognition-first lifecycle {[}7{]}.}

{\small
\begin{longtable}[]{@{}
  >{\raggedright\arraybackslash}p{(\columnwidth - 4\tabcolsep) * \real{0.14}}
  >{\raggedright\arraybackslash}p{(\columnwidth - 4\tabcolsep) * \real{0.38}}
  >{\raggedright\arraybackslash}p{(\columnwidth - 4\tabcolsep) * \real{0.48}}@{}}
\toprule\noalign{}
\begin{minipage}[b]{\linewidth}\raggedright
Step
\end{minipage} & \begin{minipage}[b]{\linewidth}\raggedright
As practiced (performance first)
\end{minipage} & \begin{minipage}[b]{\linewidth}\raggedright
Recognition-first lifecycle
\end{minipage} \\
\midrule\noalign{}
\endhead
\bottomrule\noalign{}
\endlastfoot
Elicit & Lab efficacy; awareness of the product & Observe where, when, and by whom water is collected \\
Interpret & Low use read as low awareness & Treatment must fit the trip to the source \\
Validate & Skipped & Households confirm cost, effort, and visibility barriers \\
Trace & Bottles sold for home use & Free dispenser at the spring, with a local promoter \\
Test & Pathogen kill; under 10\% regular use & Over 50\% sustained use two years later \\
\end{longtable}}

\hypertarget{our-position-recognition-before-readiness}{%
\section{4 Our Position: Recognition Before Readiness}\label{our-position-recognition-before-readiness}}

From the problem and the case, we take the following position: \textbf{community recognition is an engineering requirement, not an ethical add-on: it must be validated before design, and AI in real-world engineering applications is ready only when it recognizes, empowers, and adapts to the community it serves, not merely when it performs well.} In engineering terms, recognition is part of validation, and validation must begin before the design is frozen. The position has a process half, recognition as a requirement, and an evaluation half, readiness as a relation.

\textbf{Recognition as a requirement.} Engineers already treat safety as a requirement, not a communications task; recognition belongs in the same category. We use \emph{recognition} as HCI work on designing with marginalized communities does: design starts from how people's lives, constraints, and agency are actually organized, not from the designer's categories {[}23{]}. A recognition requirement states \emph{whose} meaning it reflects, \emph{what} that meaning is, the \emph{constraint} it places on design, and the \emph{acceptance criterion} the community would use (Appendix A). It follows a five-step lifecycle that mirrors standard requirements engineering (Figure 1):

\begin{enumerate}
\def\labelenumi{\arabic{enumi}.}
\item
  \textbf{Elicit} through interviews, observation, and co-observation with knowledge holders {[}18{]}.
\item
  \textbf{Interpret} what was heard into candidate requirements. This is where misrecognition happens, whether the interpreter is a person or a model; even domain experts describe computational text analysis as an interpretive loop that depends on human judgment {[}19{]}.
\item
  \textbf{Validate} by returning each requirement to community members to confirm, correct, or reject before the design is frozen.
\item
  \textbf{Trace} each design decision to the requirement it serves.
\item
  \textbf{Test} the built system against recognition requirements as well as technical ones.
\end{enumerate}

\begin{figure}[t]
\centering
\includegraphics[width=\linewidth]{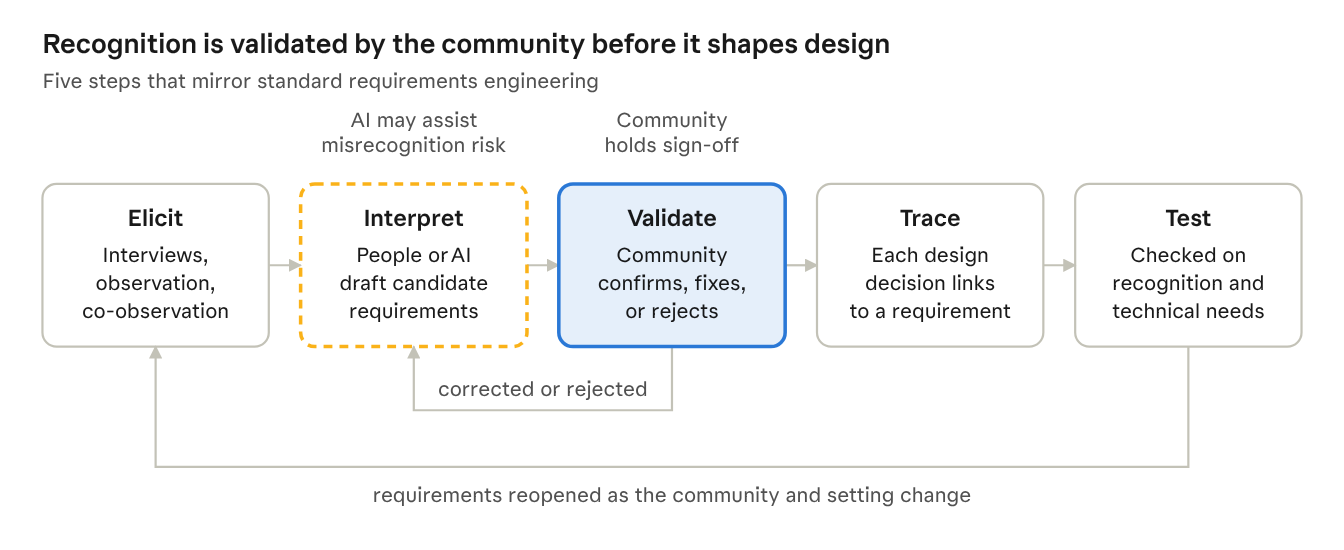}
\caption*{\textbf{Figure 1: The recognition requirement lifecycle, the process half of our position.} AI may assist at interpretation, where misrecognition is most likely, but every requirement passes community validation before design, and requirements are reopened as the community and its setting change.}
\end{figure}

Validation has four properties: \emph{fidelity} (the requirement matches what was meant), \emph{confirmation} (the community signs off, not only the engineers), \emph{provenance} (who said what, with what consent {[}3{]}), and \emph{revisability} (requirements can be reopened). AI may help at interpretation, but AI-produced requirements must pass validation like any other (Appendix C). Built this way, AI tools can carry recognition from the start, as with culturally appropriate AI for reproductive well-being {[}22{]}.

\textbf{Readiness as a relation.} Verification treats readiness as a property of the system. We treat it as a property of a system \emph{in relation to} a community: the same model can be ready in one place and not in another. Three capacities define the relation (Figure 2; Appendix B).

\emph{Recognizes:} inputs, outputs, and design reflect validated community meaning. The siting model in Section 3 fails this test if it cannot see which springs people use. \emph{Empowers:} the community holds authority where the system and local knowledge disagree, including over the data used to build it {[}3{]}. In Kenya, locally elected promoters were part of the working design {[}7{]}. Participation without decision power risks cooptation {[}1{]}; communities should set an algorithm's role rather than accept it {[}13{]}, and may refuse to share knowledge that would be extracted {[}11{]}. \emph{Adapts:} the system is revisited as conditions change, since households change sources, seasons shift, and water is recontaminated after collection {[}10{]}.

\begin{figure}[t]
\centering
\includegraphics[width=\linewidth]{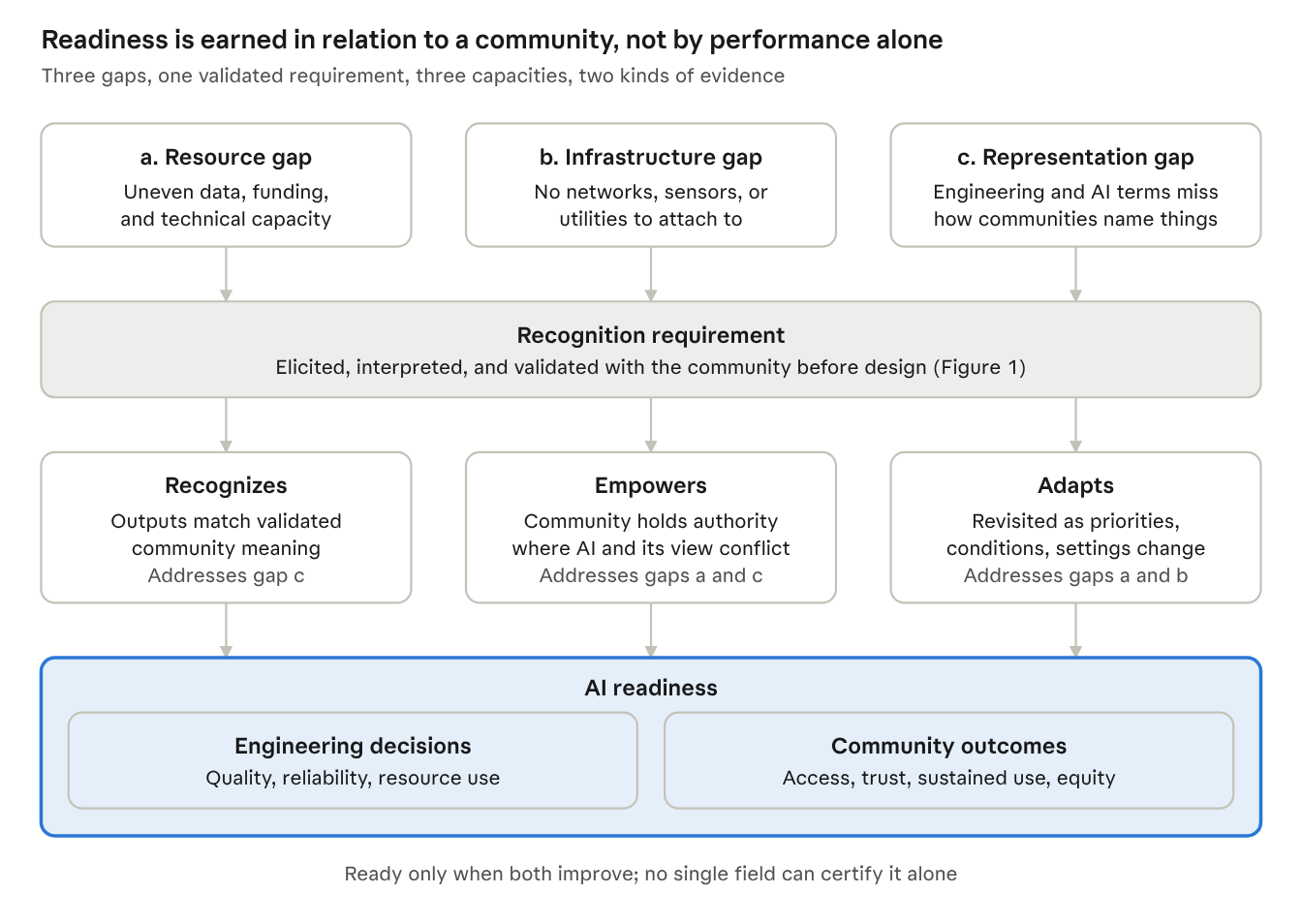}
\caption*{\textbf{Figure 2: Relational readiness, the evaluation half of our position.} The three gaps that verification misses feed a validated recognition requirement, which three capacities carry forward; readiness is judged on engineering and community outcomes together.}
\end{figure}

Readiness is then judged on two kinds of evidence together: engineering outcomes (residual chlorine, reliability, cost) and community outcomes (sustained use, access, trust, equity). In Kenya, the decisive evidence was sustained use two years on, not pathogen kill in the lab {[}7{]}.

\hypertarget{beyond-kenya}{%
\section{5 Beyond Kenya}\label{beyond-kenya}}

A point-of-use filter developed with a Navajo potter embedded treatment media in a culturally meaningful ceramic form, making recognition a design input from the start {[}15, 18{]}. Potable reuse plants with comparable treatment met acceptance or rejection depending on how the water was named {[}27{]}: identical verification, different validation. Indian farmers facing a language mismatch with advisory services adopted fewer beneficial technologies {[}9{]}, and similar gaps appear in Global South fish farming {[}21{]}.

\hypertarget{implications-for-engineering-practice}{%
\section{6 Implications for Engineering Practice}\label{implications-for-engineering-practice}}

The position asks for four changes to standard practice; Appendices B and C give a checklist and a protocol:

\begin{itemize}
\item
  \textbf{Write recognition requirements into the specification,} beside performance and safety requirements.
\item
  \textbf{Validate them with the community before design freeze,} and treat AI-generated requirements as drafts until validated.
\item
  \textbf{Add community acceptance tests,} such as sustained use, access, and trust measured in the field, not only in the lab.
\item
  \textbf{Report both kinds of evidence} in papers and reviews, so that verified-but-not-validated systems are visible.
\end{itemize}

\emph{Is this just participatory design?} Participatory design invites input; we make recognition a traceable requirement that gates readiness. \emph{Who speaks for the community?} Requirements must record whose meaning they reflect, including dissent {[}14{]}. \emph{Will better models fix this?} Not alone: cultural prompting helps only in some settings {[}26{]}. This paper is conceptual; an empirical test of the validation step is under way.

\hypertarget{conclusion}{%
\section{7 Conclusion}\label{conclusion}}

The problem is not that engineers ignore communities. It is that engineering practice has no place to put what communities mean, and AI is beginning to fill that place with its own defaults. The Kenyan trials show the cost: an effective technology went largely unused until its design fit how people live with water. We propose giving recognition a place in the specification, validating it before design, and judging AI ready only when it recognizes, empowers, and adapts to the people it serves. A system that is verified but not validated is not ready.

\hypertarget{references}{%
\section{References}\label{references}}

{[}1{]} Abeba Birhane, William Isaac, Vinodkumar Prabhakaran, Mark Díaz, Madeleine Clare Elish, Iason Gabriel, and Shakir Mohamed. 2022. Power to the People? Opportunities and Challenges for Participatory AI. In \emph{Equity and Access in Algorithms, Mechanisms, and Optimization (EAAMO '22)}, October 6--9, 2022, Arlington, VA, USA. ACM, New York, NY, USA, 8 pages. \url{https://doi.org/10.1145/3551624.3555290}

{[}2{]} Barry W. Boehm. 1984. Verifying and Validating Software Requirements and Design Specifications. \emph{IEEE Software} 1, 1 (January 1984), 75--88. \url{https://doi.org/10.1109/MS.1984.233702}

{[}3{]} Stephanie Russo Carroll, Ibrahim Garba, Oscar L. Figueroa-Rodríguez, Jarita Holbrook, Raymond Lovett, Simeon Materechera, Mark Parsons, Kay Raseroka, Desi Rodriguez-Lonebear, Robyn Rowe, Rodrigo Sara, Jennifer D. Walker, Jane Anderson, and Maui Hudson. 2020. The CARE Principles for Indigenous Data Governance. \emph{Data Science Journal} 19 (2020), Article 43, 1--12. \url{https://doi.org/10.5334/dsj-2020-043}

{[}4{]} Avijoy Chakma, Adity Khisa, Soham Khisa, Jannatun Noor, and Sharifa Sultana. 2026. Re-educating Educated Ones: A Case Study on Chakma Language Revitalization in Chittagong Hill Tracts. In \emph{Proceedings of the 2026 CHI Conference on Human Factors in Computing Systems (CHI '26)}, April 13--17, 2026, Barcelona, Spain. ACM, New York, NY, USA, 17 pages. \url{https://doi.org/10.1145/3772318.3790892}

{[}5{]} Shiloh Deitz and Katie Meehan. 2019. Plumbing Poverty: Mapping Hot Spots of Racial and Geographic Inequality in U.S. Household Water Insecurity. \emph{Annals of the American Association of Geographers} 109, 4 (2019), 1092--1109. \url{https://doi.org/10.1080/24694452.2018.1530587}

{[}6{]} Johannes Haushofer, Michael Kremer, Ricardo Maertens, and Brandon Joel Tan. 2021. \emph{Water Treatment and Child Mortality: Evidence from Kenya}. NBER Working Paper No.~29447 (November 2021). National Bureau of Economic Research, Cambridge, MA, USA. \url{https://doi.org/10.3386/w29447}

{[}7{]} Michael Kremer, Edward Miguel, Clair Null, and Alix Zwane. n.d. Chlorine Dispensers for Safe Water. Innovations for Poverty Action (IPA). \url{https://poverty-action.org/chlorine-dispensers-safe-water}

{[}8{]} Suhas Govind Joshi, Christopher Hagen Tolloczko, Snorre Wenaas, Ola Juul Holm, and Martin Lorentz Fagersand Langved. 2024. Investigating How Generative AI Affects Decision-Making in Participatory Design. In \emph{Nordic Conference on Human-Computer Interaction (NordiCHI 2024)}, October 13--16, 2024, Uppsala, Sweden. ACM, New York, NY, USA, 14 pages. \url{https://doi.org/10.1145/3679318.3685384}

{[}9{]} Apoorv Gupta, Jacopo Ponticelli, and Andrea Tesei. 2026. Language Barriers, Technology Adoption and Productivity: Evidence from Agriculture in India. \emph{The Review of Economics and Statistics} (October 2026), 1--11. \url{https://doi.org/10.1162/rest_a_01501}

{[}10{]} Michael Kremer, Jessica Leino, Edward Miguel, and Alix Peterson Zwane. 2011. Spring Cleaning: Rural Water Impacts, Valuation, and Property Rights Institutions. \emph{The Quarterly Journal of Economics} 126, 1 (February 2011), 145--205. \url{https://doi.org/10.1093/qje/qjq010}

{[}11{]} Veronica Matthews, Kristina Vine, Amba-Rose Atkinson, Jo Longman, et al.~2023. Justice, culture, and relationships: Australian Indigenous prescription for planetary health. \emph{Science} 381, 6658 (August 2023), 636--641. \url{https://doi.org/10.1126/science.adh9949}

{[}12{]} Ramaravind Kommiya Mothilal, Faisal M. Lalani, Syed Ishtiaque Ahmed, Shion Guha, and Sharifa Sultana. 2025. Talking About the Assumption in the Room. In \emph{CHI Conference on Human Factors in Computing Systems (CHI '25)}, April 26--May 01, 2025, Yokohama, Japan. ACM, New York, NY, USA, 16 pages. \url{https://doi.org/10.1145/3706598.3713958}

{[}13{]} ATM Mizanur Rahman, Md Romael Haque, and Sharifa Sultana. 2026. DAIEM: Decolonizing Algorithm's Role as a Team-member in Informal E-market. In \emph{ACM SIGCAS/SIGCHI Conference on Computing and Sustainable Societies (COMPASS '26)}, July 27--31, 2026, Virtual Event, USA. ACM, New York, NY, USA, 17 pages. \url{https://doi.org/10.1145/3811242.3819090}

{[}14{]} Manika Saha, Tom Bartindale, Sharifa Sultana, Gillian Oliver, Dan Richardson, Shakuntala Haraksingh Thilsted, Syed Ishtiaque Ahmed, and Patrick Olivier. 2022. Commissioning Development: Grantmaking, Community Voices, and their Implications for ICTD. In \emph{International Conference on Information \& Communication Technologies and Development 2022 (ICTD2022)}, June 27--29, 2022, Seattle, WA, USA. ACM, New York, NY, USA, 18 pages. \url{https://doi.org/10.1145/3572334.3572402}

{[}15{]} Navid B. Saleh. 2025. Empathic design as a platform for nano-enabled water treatment. \emph{Nature Water} 3 (August 2025), 842--843. \url{https://doi.org/10.1038/s44221-025-00482-z}

{[}16{]} Navid B. Saleh and Sharifa Sultana. 2026. AI in Human-Centered Environmental Engineering: Assessing AI's Roles in Lowering Barriers. \emph{Environmental Engineering} \emph{Science} (under review).

{[}17{]} Navid B. Saleh, Karolin Obert, Himadri S. Sarker, Nafisa Tasnim, and Leah Chong. 2026. From Words to Water: Language, AI, and Culturally Grounded Water Technologies. \emph{Nature Water} (in review).

{[}18{]} Himadri S. Sarker, Leander Goldtooth, Deanna Tso, Jaren Numkena, Leah M. Chong, and Navid B. Saleh. 2026. Bridging Indigenous and scientific knowledge systems is key to water innovation. \emph{Nature Water} 4 (April 2026), 408--412. \url{https://doi.org/10.1038/s44221-026-00623-y}

{[}19{]} Alexandra Schofield, Siqi Wu, Theo Bayard de Volo, Tatsuki Kuze, Alfredo Gomez, and Sharifa Sultana. 2025. ``My Very Subjective Human Interpretation'': Domain Expert Perspectives on Navigating the Text Analysis Loop for Topic Models. \emph{Proc. ACM Hum.-Comput. Interact.} 9, 1, Article GROUP22 (January 2025), 30 pages. \url{https://doi.org/10.1145/3701201}

{[}20{]} Sharifa Sultana, Syed Ishtiaque Ahmed, and Jeffrey M. Rzeszotarski. 2023. Communicating Consequences: Visual Narratives, Abstraction, and Polysemy in Rural Bangladesh. In \emph{Proceedings of the 2023 CHI Conference on Human Factors in Computing Systems (CHI '23)}, April 23--28, 2023, Hamburg, Germany. ACM, New York, NY, USA, 19 pages. \url{https://doi.org/10.1145/3544548.3581149}

{[}21{]} Sharifa Sultana, Rokeya Akter, Zinnat Sultana, Salim Reza, Syed Ishtiaque Ahmed, and Jeffrey M. Rzeszotarski. 2024. Understanding Environmental Sustainability and Information Practices in Global South Fish Farming. In \emph{Extended Abstracts of the CHI Conference on Human Factors in Computing Systems (CHI EA '24)}, May 11--16, 2024, Honolulu, HI, USA. ACM, New York, NY, USA, 7 pages. \url{https://doi.org/10.1145/3613905.3650831}

{[}22{]} Sharifa Sultana, Hafsah Mahzabin Chowdhury, Zinnat Sultana, and Nervo Verdezoto. 2025. `Socheton': A Culturally Appropriate AI Tool to Support Reproductive Well-being. In \emph{Proceedings of the 2025 ACM Designing Interactive Systems Conference (DIS '25)}. Association for Computing Machinery, New York, NY, USA, 3098--3116. \url{https://doi.org/10.1145/3715336.3735725}

{[}23{]} Sharifa Sultana, François Guimbretière, Phoebe Sengers, and Nicola Dell. 2018. Design within a Patriarchal Society: Opportunities and Challenges in Designing for Rural Women in Bangladesh. In \emph{Proceedings of the 2018 CHI Conference on Human Factors in Computing Systems (CHI '18)}. Association for Computing Machinery, New York, NY, USA, Paper 536, 1--13. \url{https://doi.org/10.1145/3173574.3174110}

{[}24{]} Sharifa Sultana, Rupali Tasnim Samad, Mehzabin Haque, Zinnat Sultana, Zulkarin Jahangir, B M Mainul Hossain, Rashed Mujib Noman, and Syed Ishtiaque Ahmed. 2026. Bangladesh AI Readiness: Gaps in Curriculum, Infrastructure, and Governance. In \emph{ACM SIGCAS/SIGCHI Conference on Computing and Sustainable Societies (COMPASS '26)}, July 27--31, 2026, Virtual Event, USA. ACM, New York, NY, USA, 14 pages. \url{https://doi.org/10.1145/3811242.3819093}

{[}25{]} Sharifa Sultana, Renwen Zhang, Hajin Lim, and Maria Antoniak. 2022. Narrative Datasets through the Lenses of NLP and HCI. In \emph{Proceedings of the Second Workshop on Bridging Human--Computer Interaction and Natural Language Processing}, July 15, 2022. Association for Computational Linguistics, 47--54. \url{https://aclanthology.org/2022.hcinlp-1.7}

{[}26{]} Yan Tao, Olga Viberg, Ryan S. Baker, and René F. Kizilcec. 2024. Cultural bias and cultural alignment of large language models. \emph{PNAS Nexus} 3, 9 (September 2024), pgae346. \url{https://doi.org/10.1093/pnasnexus/pgae346}

{[}27{]} Cecilia Tortajada and Sunil Nambiar. 2019. Communications on Technological Innovations: Potable Water Reuse. \emph{Water} 11, 2 (January 2019), 251. \url{https://doi.org/10.3390/w11020251}

{[}28{]} Md Arid Hasan, Ruwad Naswan, Farhan Samir, Sharifa Sultana, and Syed Ishtiaque Ahmed. 2026. When English Rewrites Local Knowledge: Global Narrative Dominance in Large Language Models. \emph{arXiv preprint arXiv:2605.30481} (May 2026). \url{https://doi.org/10.48550/arXiv.2605.30481}

\hypertarget{appendices}{%
\clearpage
\section{Appendices}\label{appendices}}

The appendices turn the paper's method into tools that engineering teams can adapt. They make no new empirical claims. The Kenyan entries are illustrative reconstructions from published findings {[}7, 10{]}, not specifications used in those studies.

\hypertarget{a-recognition-requirement-template}{%
\subsection{A Recognition Requirement Template}\label{a-recognition-requirement-template}}

Each recognition requirement is written and tracked like any other requirement in a specification. Table A1 lists the fields and fills them in for the Kenyan chlorine case.

\textbf{Table A1: Recognition requirement template, with an illustrative Kenyan example.}

{\small
\begin{longtable}[]{@{}
  >{\raggedright\arraybackslash}p{(\columnwidth - 4\tabcolsep) * \real{0.20}}
  >{\raggedright\arraybackslash}p{(\columnwidth - 4\tabcolsep) * \real{0.38}}
  >{\raggedright\arraybackslash}p{(\columnwidth - 4\tabcolsep) * \real{0.42}}@{}}
\toprule\noalign{}
\begin{minipage}[b]{\linewidth}\raggedright
Field
\end{minipage} & \begin{minipage}[b]{\linewidth}\raggedright
What it records
\end{minipage} & \begin{minipage}[b]{\linewidth}\raggedright
Illustrative example (Kenya)
\end{minipage} \\
\midrule\noalign{}
\endhead
\bottomrule\noalign{}
\endlastfoot
ID & A unique identifier, so design decisions and tests can trace back to it & RR-01 \\
Whose meaning & Which community members and subgroups were consulted, including those who disagree & Households that collect drinking water at local springs \\
What meaning & How the community understands the resource, the risk, and the intervention & Water is handled at the spring and on the walk home; buying and dosing chlorine at home is extra cost and effort \\
Constraint on design & What the design must or must not do as a result & Treatment must happen at the point of collection, at no or near-zero cost to households \\
Acceptance criterion & What the community would count as success & Households treat their water routinely, months after launch, without repeated campaigns \\
Source and consent & Who said it, how it was recorded, and under what consent and data agreement {[}3{]} & Interviews and observation at springs; consent and data use agreed with the community \\
Validation status & Confirmed, corrected, rejected, or open; with date and who reviewed it & Not assessed in the cited studies; household validation is proposed \\
Linked tests & The engineering and community tests that check this requirement & Residual chlorine in stored water; sustained use at 6 and 24 months \\
Review trigger & Events that reopen the requirement & Change of water source, season, price, or supply arrangement \\
\end{longtable}}

\hypertarget{b-relational-readiness-checklist}{%
\subsection{B Relational Readiness Checklist}\label{b-relational-readiness-checklist}}

Table B1 extends a conventional readiness review. A system is ready only when every row has evidence and a sign-off, and when engineering and community outcomes both meet their acceptance criteria.

\textbf{Table B1: Questions, evidence, and sign-off for relational readiness.}

{\small
\begin{longtable}[]{@{}
  >{\raggedright\arraybackslash}p{(\columnwidth - 6\tabcolsep) * \real{0.14}}
  >{\raggedright\arraybackslash}p{(\columnwidth - 6\tabcolsep) * \real{0.36}}
  >{\raggedright\arraybackslash}p{(\columnwidth - 6\tabcolsep) * \real{0.28}}
  >{\raggedright\arraybackslash}p{(\columnwidth - 6\tabcolsep) * \real{0.22}}@{}}
\toprule\noalign{}
\begin{minipage}[b]{\linewidth}\raggedright
Capacity
\end{minipage} & \begin{minipage}[b]{\linewidth}\raggedright
Question
\end{minipage} & \begin{minipage}[b]{\linewidth}\raggedright
Evidence
\end{minipage} & \begin{minipage}[b]{\linewidth}\raggedright
Signed off by
\end{minipage} \\
\midrule\noalign{}
\endhead
\bottomrule\noalign{}
\endlastfoot
Recognizes & Can every design input be traced to a validated recognition requirement? & Traceability matrix & Engineering lead and community partner \\
Recognizes & Do AI interpretations match what participants meant? & Community-rated fidelity on a sample (Appendix C) & Community partners \\
Empowers & Who can override, pause, or reshape the system? & Documented decision rights & Community governance body \\
Empowers & Who governs the data used to build and adapt the system? & Data agreement consistent with CARE principles {[}3{]} & Community and institution \\
Empowers & Can people decline to participate or share knowledge without penalty? & Consent records and review approvals & Ethics and community review \\
Adapts & When and why are requirements revisited? & Review schedule and triggers (Table A1) & Project team \\
Adapts & Does the system work in every setting the community actually has? & Field tests per setting (e.g., piped, hauled, point-of-use water) & Engineering and community partners \\
Readiness & Are engineering outcomes met? & Performance and reliability tests & Engineering \\
Readiness & Are community outcomes met? & Sustained use, access, and trust, measured in the field & Community partners \\
\end{longtable}}

\hypertarget{c-protocol-for-validating-ai-drafted-requirements}{%
\subsection{C Protocol for Validating AI-Drafted Requirements}\label{c-protocol-for-validating-ai-drafted-requirements}}

When a team uses an AI model, such as an LLM, to turn interviews or other community language into candidate requirements, we recommend the following steps.

\begin{enumerate}
\def\labelenumi{\arabic{enumi}.}
\item
  \textbf{Agree on data use first.} Do not send community material to a model without an agreement on how the data will be stored, used, and shared {[}3{]}.
\item
  \textbf{Require traceable drafts.} Each AI-drafted requirement must cite the passages it came from; drop drafts that cannot be traced.
\item
  \textbf{Flag translations.} Mark every place where a local term was mapped to an engineering term, and keep the original term beside it {[}4, 28{]}.
\item
  \textbf{Review with participants.} Present each requirement in plain language, and in the local language where needed, to people who were interviewed. Record whether they confirm, correct, or reject it.
\item
  \textbf{Report fidelity.} Report the share of requirements confirmed, corrected, and rejected, and what was changed. A high correction rate is a finding, not a failure.
\item
  \textbf{Compare with human analysis.} On a subset, compare the model's drafts with independent human interpretation to see where they diverge {[}19, 25{]}.
\item
  \textbf{Freeze only what is validated.} Only confirmed or corrected requirements enter the design baseline; the rest stay open.
\item
  \textbf{Revisit after use.} Reopen requirements after field use, or when a review trigger in Table A1 occurs.
\end{enumerate}

\hypertarget{d-glossary}{%
\subsection{D Glossary}\label{d-glossary}}

\textbf{Verification.} Checking that a system meets its specification: did we build the product right? {[}2{]}

\textbf{Validation.} Checking that the system meets the needs it was built for: did we build the right product? {[}2{]}

\textbf{Recognition.} Understanding a community on its own terms, including how people's lives, constraints, and agency are organized {[}23{]}.

\textbf{Recognition requirement.} A specified, validated, and traceable statement of community meaning that constrains design (Appendix A).

\textbf{Relational readiness.} Readiness judged for a system in relation to a specific community: whether it recognizes, empowers, and adapts.

\textbf{Representation gap.} The mismatch between engineering or AI vocabularies and the concepts a community uses.

\textbf{Provenance.} A record of who contributed a piece of knowledge, how it was recorded, and under what consent.

\end{document}